\documentclass{article}
\PassOptionsToPackage{hyphens}{url}
\usepackage[table]{xcolor}
\usepackage{spconf,amsmath,amssymb,graphicx,hyperref,booktabs,multirow,makecell,tabularx,marvosym,cite,pfnote}
\hypersetup{hidelinks}
\newcolumntype{Y}{>{\centering\arraybackslash}X}

\newcommand{\methodname}{TSDeceiver}
\newcommand{\cB}{\mathcal{B}}
\newcommand{\cE}{\mathcal{E}}
\newcommand{\cT}{\mathcal{T}}
\newcommand{\cI}{\mathcal{I}}

\title{Same Glyphs, Different Code Points: Imperceptible Adversarial Attacks on Tibetan Language Models via Coded Character Set Switching}

\name{
	Xi Cao$^{\heartsuit\spadesuit}$, 
	Yuan Sun$^{\heartsuit\spadesuit}$$\textsuperscript{\Letter}$, 
	Shiwei Dong$^{\diamondsuit\clubsuit}$, 
	Zeguang Huang$^{\diamondsuit\clubsuit}$, 
	Nuo Qun$^{\diamondsuit\clubsuit}$
	\thanks{\Letter~Corresponding author.}
}
\address{
	\normalsize
	$^{\heartsuit}$Minzu University of China, Beijing, China\\
	\normalsize
	$^{\spadesuit}$Minority Languages Branch, National Language Resource Monitoring \& Research Center, Beijing, China\\
	\normalsize
	$^{\diamondsuit}$Xizang University, Lhasa, China\\
	\normalsize
	$^{\clubsuit}$The State Key Laboratory of Tibetan Intelligence, Lhasa, China
	\\
	\normalsize
	\texttt{\href{mailto:caoxi@muc.edu.cn}{caoxi@muc.edu.cn}, \href{mailto:sunyuan@muc.edu.cn}{sunyuan@muc.edu.cn}}
}

\begin{document}
\ninept
\maketitle
\begin{abstract}
An imperceptible textual adversarial attack should mislead a model without changing what a reader sees, yet existing attacks either alter what is written, as homoglyphs do, or inject characters foreign to the script.
Neither is necessary when a script admits more than one coded character set (CCS).
In China's national standards for Tibetan, the basic set spells each stacked cluster as a sequence of code points, whereas the extension sets encode the same cluster as a single private-use code point.
Re-encoding a syllable between the two sets moves the text far in the input space of a model without disturbing one grapheme of what the reader reads, and, unlike its analogues in Korean and Arabic, provably survives Unicode normalization form.
We propose \methodname{}, a score-based black-box attack that aligns the two sets cluster by cluster and switches syllables by probability-weighted saliency with linearly many queries.
On eight victim models, it lowers accuracy by up to 50.49 percentage points at the highest visual similarity among all compared attacks, whereas code-point-level and embedding-based metrics misjudge its perceptibility.
Canonicalizing the extension sets in the tokenizer is an exact, retraining-free defense.
\end{abstract}
\section{Introduction}
\label{sec:intro}

Deep neural networks are vulnerable to adversarial examples, i.e., inputs perturbed imperceptibly so as to induce confident misclassification~\cite{DBLP:journals/corr/SzegedyZSBEGF13,DBLP:journals/corr/GoodfellowSS14}.
Jia and Liang showed that the vulnerability carries over to natural language processing (NLP), where distractor sentences mislead reading comprehension systems~\cite{jia-liang-2017-adversarial}; textual attacks have since diversified in perturbation granularity, adversary knowledge, and target task~\cite{10.1145/3593042,11440314}, and even state-of-the-art language models remain susceptible~\cite{asante-etal-2026-decomposed}.

Attacks differ chiefly in how they operationalize imperceptibility.
Most substitute semantically similar words drawn from static embeddings~\cite{alzantot-etal-2018-generating}, lexical resources~\cite{ren-etal-2019-generating}, or masked language models~\cite{garg-ramakrishnan-2020-bae}; such substitutions aim to preserve meaning but visibly change the text.
Visual attacks go further.
\begin{figure}[t]
	\centering
	\includegraphics[width=\linewidth]{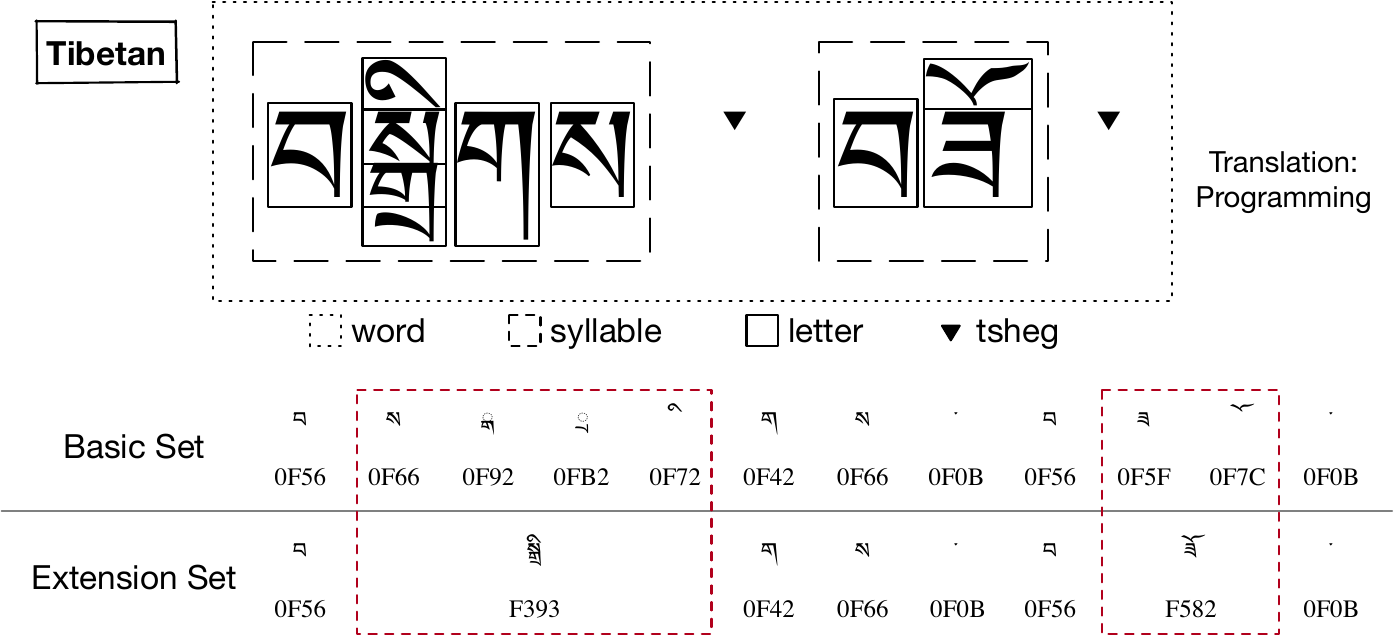}
	\caption{CCS switching in Tibetan. The word ``programming'' spans 12 code points in the basic set but 8 in the extension sets, where its two clusters become the private-use code points U+F393 and U+F582. The orthography is identical, yet the code-point Levenshtein distance is 6.}
	\label{fig:tibetan}
\end{figure}
\begin{figure}[h!]
	\centering
	\includegraphics[width=0.84\linewidth]{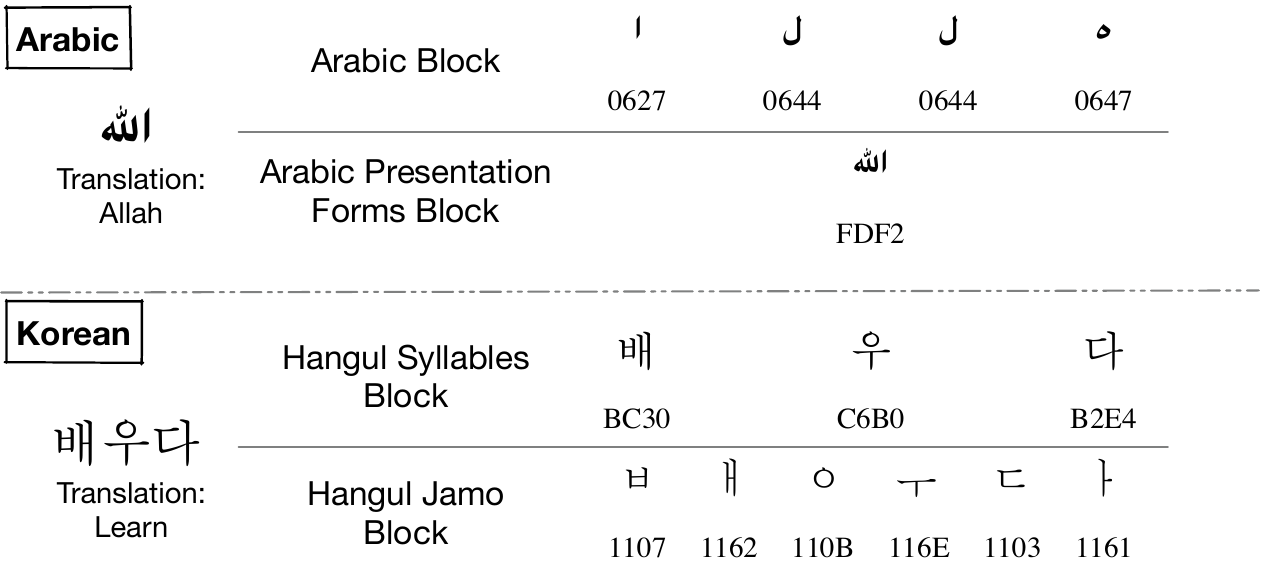}
	\caption{CCS switching beyond Tibetan: the Arabic word ``Allah'' as four letters or one Presentation Forms ligature, and the Korean word ``learn'' as three precomposed syllables or six conjoining jamo. Unlike the Tibetan pair in Fig.~\ref{fig:tibetan}, each pair is equated by Unicode normalization (NFKC or NFKD for Arabic; any form for Korean).}
	\label{fig:arabic_korean}
\end{figure}
Eger et al. replaced characters with visually similar ones~\cite{eger-etal-2019-text}; Boucher et al. used invisible characters, homoglyphs, reorderings, and deletions to break open-source and commercial models with little or no visible change~\cite{9833641}; Kaing et al. derived glyph-level perturbations for abugidas to attack neural machine translation and improve its robustness~\cite{kaing-etal-2024-robust}; and Cao et al. substituted Tibetan syllables with look-alikes retrieved from a database of rendered syllable images~\cite{10889732}.
Each of these perturbations still alters what is written: a homoglyph or a look-alike syllable is a different character or syllable, and invisible or control characters are foreign to the text and can be stripped before tokenization.

We study a perturbation that changes how a text is encoded but not what is written.
A script may be encoded by more than one \emph{coded character set} (CCS), i.e., more than one assignment of its characters or clusters to code points, so that two encodings of the same text display the same graphemes yet differ as code-point sequences.
Because a language model reads code points, or bytes derived from them, rather than glyphs, switching a text between CCSs yields a perturbation that is large in the input space of the model yet null in the orthography that a reader reads.
In signal-processing terms, the attack exploits the non-injectivity of the map from code points to written text.
To the best of our knowledge, this phenomenon has not been exploited as an adversarial attack, and its effect on NLP systems has not been measured.

Tibetan, a cross-border language used in parts of China, India, Pakistan, Nepal, and Bhutan with an extensive classical literature~\cite{10889732,10.1145/3654811,https://doi.org/10.1049/cit2.70029}, makes the phenomenon concrete (Fig.~\ref{fig:tibetan}).
Its script is an abugida whose 30 consonant letters and 4 vowel signs, encoded in the Unicode Tibetan block (U+0F00--U+0FFF), combine, often by vertical stacking, into syllables delimited by the tsheg (U+0F0B).
China's national standards define two complementary encodings.
The basic set, GB~16959-1997, consistent with the Tibetan block of ISO/IEC~10646, spells a stacked cluster as a sequence of code points composed at rendering time.
The extension sets, GB/T~20542-2006 (Extension~A) and GB/T~22238-2008 (Extension~B), instead assign each cluster they cover a single precomposed code point in private-use space: U+F300--U+F8FF in the Private Use Area (PUA) of the Basic Multilingual Plane for Extension~A, and U+F0000--U+F163F in Supplementary Private Use Area-A for Extension~B.
The same Tibetan text thus admits two standard-compliant encodings.

The phenomenon extends beyond Tibetan (Fig.~\ref{fig:arabic_korean}), but with a crucial difference.
In Korean, a precomposed Hangul syllable (U+AC00--U+D7A3) is canonically equivalent to its sequence of conjoining jamo (U+1100--U+11FF); in Arabic-script languages, ligatures and contextual forms encoded as Presentation Forms (U+FB50--U+FDFF, U+FE70--U+FEFF) are compatibility equivalents of the base letters.
Unicode normalization therefore resolves both: all four normalization forms equate the Korean pair, and the compatibility forms NFKC and NFKD equate the Arabic pair.
The Tibetan extension sets, in contrast, are defined outside Unicode: private-use code points carry no decomposition mapping, so every normalization form leaves them intact, including the NFKC-based normalization that SentencePiece tokenizers apply by default~\cite{kudo-richardson-2018-sentencepiece}.
Normalization is equally powerless against other encodings defined outside Unicode, such as TACE16 for Tamil\footnote{\url{https://en.wikipedia.org/wiki/Tamil_All_Character_Encoding}}, which also places precomposed syllables in the PUA, and the legacy Zawgyi encoding of Burmese\footnote{\url{https://en.wikipedia.org/wiki/Zawgyi_font}}, which remains in circulation alongside Unicode.
We therefore study Tibetan as a representative of this harder, normalization-resistant class.

Our contributions are threefold.
First, we identify CCS switching as an attack surface of NLP systems, prove that normalization offers no protection when the alternative CCS lies outside Unicode, and derive an exact, retraining-free defense.
Second, we propose \textit{\methodname}\footnote{\url{https://github.com/metaphors/TSAttack}}, a score-based black-box attack that aligns the Tibetan basic and extension sets through a cluster-level mapping table and orders switches by probability-weighted syllable saliency; it preserves the orthography exactly, issues at most $1+3n$ queries for an $n$-syllable input, and needs no embeddings, masked language models, or visual similarity databases.
Third, on eight victim models, \methodname{} attains the highest visual similarity among all compared attacks while substantially degrading accuracy, and code-point-level and embedding-based metrics misjudge its perceptibility.

\section{Method}
\label{sec:method}

\subsection{Problem Formulation and Threat Model}
\label{sec:formulation}

Let $F$ be a classifier with class probabilities $P(\cdot\mid x)$ and prediction $F(x)=\operatorname*{arg\,max}_{\hat{y}\in\mathcal{Y}}P(\hat{y}\mid x)$, and let $y=F(x)$ be the ground-truth label of a correctly classified input $x$.
An attack seeks an $x'$ with $F(x')\neq y$ that a human reader cannot distinguish from $x$.
Let $\gamma(x)$ denote the orthography of a code-point sequence $x$, i.e., the sequence of graphemes that $x$ spells, and $\rho(x)$ its image rendered in a given font; a reader sees $\rho(x)$ and reads $\gamma(x)$, whereas $F$ consumes $x$ itself.
Homoglyph and look-alike attacks seek an $x'$ with $\gamma(x')\neq\gamma(x)$ but $\rho(x')\approx\rho(x)$, and invisible-character attacks insert code points foreign to the script.
We instead search the preimage $\gamma^{-1}(\gamma(x))$ for \emph{re-encodings} of $x$, i.e., sequences that spell the same graphemes with the characters of another CCS of the same script.
Every such $x'$ satisfies $\gamma(x')=\gamma(x)$ by construction, yet, as $\gamma$ is many-to-one, can differ from $x$ as an input to $F$; $\rho(x')$ and $\rho(x)$ can then differ only through the glyph design of the font.
As in~\cite{10889732,10.1145/3589335.3652503,cao-etal-2023-pay-attention}, the attacker has score-based black-box access: it can query $F$ and observe $P(\cdot\mid x)$, but not the parameters, gradients, or training data of $F$.
We assume that the reader's font implements both CCSs, as several national-standard fonts do\footnote{E.g., Ucen Khyungyik (GB/T~22323-2008, GB/T~25913-2010) and Bkav bstan lean and bold (GB/T~29275/29276-2012, GB/T~29279/29280-2012).}; otherwise, private-use code points fall back to placeholder glyphs and the switch becomes visible.

\subsection{Cluster-Level Alignment of Coded Character Sets}

Tibetan text is organized hierarchically into code points, syllables, and words; segmenting $x$ at the tsheg yields its syllables, $x=(s_1,\dots,s_n)$.
We call a vertically composed unit, i.e., a root letter together with its superscribed and subscribed letters and vowel signs, a \emph{cluster}.
Let $\cB$ denote the basic set and $\cE=\cE_{A}\cup\cE_{B}$ the union of the two extension sets.
Each precomposed code point in $\cE$ denotes a cluster that $\cB$ spells letter by letter, so the two CCSs can be aligned by a mapping table
\begin{equation}
	\cT=\{(b_k,e_k)\}_{k=1}^{N},\qquad \gamma(b_k)=\gamma(e_k),
\end{equation}
which pairs each $e_k\in\cE$ with the sequence $b_k\in\cB^{+}$ that spells the same cluster; with one pair per cluster, $\cT$ is one-to-one.
Let $\phi_{\cT}(\cdot)$ scan a syllable from left to right and, at each position, replace with $e_k$ the longest $b_k$ that spans a complete cluster, i.e., that is not followed by a combining sign of the same cluster.
Requiring complete clusters ensures that no combining sign dangles after a precomposed code point, which could alter the rendering; hence $\gamma(\phi_{\cT}(s_i))=\gamma(s_i)$.
Let $\cI=\{i:\phi_{\cT}(s_i)\neq s_i\}$ index the switchable syllables and, for $i\in\cI$, let $\tilde{x}_i$ denote $x$ with $s_i$ replaced by $\phi_{\cT}(s_i)$, which differs from $x$ in the code points of one syllable and in nothing that a reader reads.
We measure the sensitivity of $F$ to the switch at position $i$ by the resulting drop in the probability of $y$,
\begin{equation}
	\Delta P_i=P(y\mid x)-P(y\mid\tilde{x}_i).
\end{equation}

\subsection{Saliency-Guided Switching}

Word saliency~\cite{li2017understandingneuralnetworksrepresentation} measures the contribution of a word to a prediction by the drop in the probability of $y$ when the word is replaced with the unknown token.
We adopt it at the syllable level: letting $\hat{x}_i$ denote $x$ with $s_i$ replaced by the unknown token $\langle\mathrm{unk}\rangle$, we define the saliency of $s_i$ as $S_i=P(y\mid x)-P(y\mid\hat{x}_i)$.
Probability weighted word saliency~\cite{ren-etal-2019-generating} scores each word by the probability drop of its best substitution, weighted by the softmax-normalized saliency of the word.
Since $s_i$ admits the single substitution $\phi_{\cT}(s_i)$, its best probability drop is $\Delta P_i$, and the score reduces to
\begin{equation}
	H_i=\operatorname{softmax}(S)_i\cdot\Delta P_i
	=\frac{\exp(S_i)}{\sum_{j=1}^{n}\exp(S_j)}\cdot\Delta P_i,\quad i\in\cI.
	\label{eq:pwws}
\end{equation}
\methodname{} switches the syllables in $\cI$ cumulatively in descending order of $H_i$ and queries $F$ after each switch; the attack succeeds as soon as $F(x')\neq y$ and fails once $\cI$ is exhausted.
It issues at most $1+n+2|\cI|\leq 1+3n$ queries: one for $P(y\mid x)$, $n$ for the saliencies, $|\cI|$ for the probability drops, and at most $|\cI|$ during switching.
Because no switch changes the orthography, no perturbation budget is required; stopping early merely reduces the number of queries and switched code points.
The resulting adversarial texts have the following properties.

\textit{Proposition 1.}
\textit{Let $x\in\cB^{*}$, and let $x'$ be obtained by applying $\phi_{\cT}$ to a nonempty subset of the syllables indexed by $\cI$. Then (i) $\gamma(x')=\gamma(x)$; (ii) $N(x')\neq N(x)$ for every Unicode normalization form $N\in\{\mathrm{NFC},\mathrm{NFD},\mathrm{NFKC},\mathrm{NFKD}\}$; and (iii) $\cT^{-1}(x')=x$, where $\cT^{-1}$ replaces every $e_k$ with $b_k$.}

\textit{Proof.}
(i) follows from $\gamma(b_k)=\gamma(e_k)$.
(ii) $x'$ contains a private-use code point. Such code points have no decomposition mapping and are not the composition of any sequence, so every $N$ preserves each of them and creates none; hence $N(x')$ contains a private-use code point, whereas $N(x)$, like $x$, contains none.
(iii) $\phi_{\cT}$ only replaces occurrences of $b_k$ with $e_k$, $x$ contains no $e_k$, and $\cT^{-1}$ is well defined because $\cT$ is one-to-one.\hfill$\square$

The analogue of (ii) fails for Korean and Arabic, where a suitable $N$ yields $N(x')=N(x)$.

\section{Experiments}
\label{sec:experiments}

\subsection{Experimental Setup}

\textbf{Victim models.}
We use four pre-trained language models (PLMs) that support Tibetan: \textit{Tibetan-BERT}~\cite{10.1145/3548608.3559255}, a monolingual PLM built upon BERT~\cite{devlin-etal-2019-bert}, and the small, base, and large variants of \textit{CINO} (v2)~\cite{yang-etal-2022-cino}, a multilingual PLM for Chinese minority languages built upon XLM-RoBERTa~\cite{conneau-etal-2020-unsupervised}.
Each is fine-tuned on two Tibetan benchmarks: \textit{TNCC-title}~\cite{10.1007/978-3-319-69005-6_39}, a news title classification dataset of 9,276 samples in 12 classes, and \textit{TU\_SA}~\cite{MESS202302007}, a manually proofread, balanced binary sentiment analysis dataset of 10,000 samples.
Each dataset is split 8:1:1 into training, validation, and test sets; we attack the resulting eight victim models\footnote{\url{https://huggingface.co/collections/UTibetNLP/tibetan-victim-language-models-669f614ecea872c7211c121c}} released by us, fine-tuned on the training sets and selected on the validation sets.

\textbf{Baselines.}
We compare against three score-based black-box Tibetan attacks.
\textit{TSAttacker}~\cite{cao-etal-2023-pay-attention} substitutes syllables selected by the cosine distance between static syllable embeddings.
\textit{TSTricker}~\cite{10.1145/3589335.3652503} generates syllable- and word-level candidates with two BERT-based masked language models equipped with syllable- and word-level tokenizers, respectively.
\textit{TSCheater}~\cite{10889732} draws syllable- and word-level candidates from a Tibetan syllable visual similarity database built on the normalized cross-correlation of rendered syllable images.
The suffixes ``-s'' and ``-w'' denote syllable- and word-level variants.

\textbf{Metrics.}
Attack effectiveness is measured by the accuracy drop value, $\mathit{ADV}=\mathrm{Acc}_{\mathrm{clean}}-\mathrm{Acc}_{\mathrm{adv}}$.
Perturbation magnitude is measured by the Levenshtein distance (\textit{LD}) between the original and adversarial texts, counted in code-point insertions, deletions, and substitutions, and semantic similarity by the cosine similarity (\textit{CS}) between their \textit{Tibetan-BERT} embeddings.
Visual similarity (\textit{VS}) is the normalized cross-correlation coefficient between the grayscale renderings $I$ and $I'$ of the two texts,
\begin{equation}
	\mathit{VS}=\frac{\sum_{p}(I_p-\bar{I})(I'_p-\bar{I}')}{\sqrt{\sum_{p}(I_p-\bar{I})^2\sum_{p}(I'_p-\bar{I}')^2}},
\end{equation}
where $p$ indexes pixels and $\bar{I}$, $\bar{I}'$ are mean intensities (OpenCV's \textit{TM\_CCOEFF\_NORMED}\footnote{\url{https://docs.opencv.org/5.0/main_modules/imgproc_object.html}}).
We follow the rendering protocol of~\cite{10889732} (font size 50, white text on a fixed-size black canvas, rendered from top left corner) but replace its font, Noto Serif Tibetan, which lacks the extension sets, with Ucen Khyungyik, which implements both CCSs.
Of these metrics, only \textit{VS} is computed on what a reader sees.

\begin{table*}[t]
	\centering
    \footnotesize
	\renewcommand{\arraystretch}{0.92}
	\caption{Attack effectiveness (\textit{ADV}), perturbation magnitude in code points (\textit{LD}), semantic similarity (\textit{CS}), and visual similarity (\textit{VS}) on the eight victim models. $\uparrow$/$\downarrow$: higher/lower is better. \textbf{Bold}: best; \underline{underlined}: second best.}
	\label{tab:results}
	\begin{tabularx}{\textwidth}{cc*{4}{Y}|*{4}{Y}}
		\toprule
		\multirow{2}{*}[-8pt]{Metric}&\multirow{2}{*}[-8pt]{Method}&\multicolumn{4}{c}{TNCC-title}&\multicolumn{4}{c}{TU\_SA} \\
		\cmidrule(r){3-6}\cmidrule(r){7-10}
		&& \makecell{Tibetan-\\BERT} & \makecell{CINO-\\small} & \makecell{CINO-\\base} & \makecell{CINO-\\large} & \makecell{Tibetan-\\BERT} & \makecell{CINO-\\small} & \makecell{CINO-\\base} & \makecell{CINO-\\large} \\
		\midrule
		\multirow{6}{*}{\textit{ADV} $\uparrow$} & TSAttacker & 0.3420 & 0.3592 & 0.3646 & 0.3430 & 0.1570 & 0.2260 & 0.2240 & 0.2660 \\
		& TSTricker-s & \textbf{0.5124} & 0.5685 & 0.5414 & \textbf{0.5426} & \textbf{0.3080} & \textbf{0.4300} & \textbf{0.4730} & \underline{0.5060} \\
		& TSTricker-w & \textbf{0.5124} & 0.5588 & 0.5566 & 0.5286 &  \underline{0.2870} & \underline{0.4050} & 0.4200 & \textbf{0.5100} \\
		& TSCheater-s & 0.4714 & \textbf{0.5717} & \underline{0.5620} & 0.5329 & 0.2810 & 0.3790 & 0.4390 & 0.4280 \\
		& TSCheater-w & \underline{0.5027} & \underline{0.5696} & \textbf{0.5696} & \underline{0.5405} & 0.2810 & 0.3770 & \underline{0.4540} & 0.4260 \\
		& \methodname{} (ours) & 0.4045 & 0.4876 & 0.5049 & 0.4725 & 0.1580 & 0.2560 & 0.2790 & 0.2730 \\
		\midrule
		\multirow{6}{*}{\textit{LD} $\downarrow$} & TSAttacker & 5.2000 & 5.6210 & 5.0638 & 5.3386 & 7.7298 & 7.4533 & \underline{8.0769} & 7.3369 \\
		& TSTricker-s & 4.0671 & 5.8856 & 5.3402 & 5.6865 & \underline{5.4887} & \underline{6.2495} & 9.2057 & \underline{6.8813} \\
		& TSTricker-w & 10.2492 & 13.0297 & 12.9511 & 12.3374 & 16.9542 & 14.2365 & 16.5066 & 16.7699 \\
		& TSCheater-s & \textbf{1.6941} & \textbf{2.5775} & \textbf{2.5713} & \textbf{2.8846} & \textbf{2.1219} & \textbf{3.5827} & \textbf{4.7923} & \textbf{3.5393} \\
		& TSCheater-w & \underline{3.1771} & \underline{3.9363} & \underline{4.0066} & \underline{4.0531} & 7.4147 & 9.0522 & 10.0106 & 8.9047 \\
		& \methodname{} (ours) & 7.2898 & 7.2611 & 6.5674 & 7.2898 & 7.5728 & 9.1866 & 9.2793 & 9.7934 \\
		\midrule
		\multirow{6}{*}{\textit{CS} $\uparrow$} & TSAttacker & \textbf{0.9653} & \underline{0.9644} & \underline{0.9678} & \underline{0.9666} & \textbf{0.9844} & \underline{0.9862} & \underline{0.9841} & \underline{0.9845} \\
		& TSTricker-s & \underline{0.9602} & 0.9543 & 0.9603 & 0.9578 & 0.9750 & 0.9793 & 0.9739 & 0.9778 \\
		& TSTricker-w & 0.8865 & 0.8870 & 0.8895 & 0.8925 & 0.9315 & 0.9384 & 0.9316 & 0.9371 \\
		& TSCheater-s & 0.9547 & \textbf{0.9734} & \textbf{0.9737} & \textbf{0.9708} & \underline{0.9785} & \textbf{0.9903} & \textbf{0.9865} & \textbf{0.9908} \\
		& TSCheater-w & 0.9447 & 0.9433 & 0.9433 & 0.9547 & 0.9417 & 0.9507 & 0.9501 & 0.9526 \\
		& \methodname{} (ours) & 0.9325 & 0.9218 & 0.9258 & 0.9236 & 0.9670 & 0.9678 & 0.9652 & 0.9682 \\
		\midrule
		\multirow{6}{*}{\textit{VS} $\uparrow$} & TSAttacker & 0.5474 & 0.5633 & 0.5642 & 0.5783 & 0.5627 & 0.5848 & 0.5856 & 0.5943 \\
		& TSTricker-s & 0.5669 & 0.5720 & 0.5684 & 0.5748 & 0.5765 & 0.6203 & 0.5769 & 0.6583 \\
		& TSTricker-w & 0.3990 & 0.4280 & 0.4246 & 0.4401 & 0.3943 & 0.4032 & 0.3941 & 0.4097 \\
		& \cellcolor{blue!5} \underline{TSCheater-s} & \cellcolor{blue!5} \underline{0.7145} & \cellcolor{blue!5} \underline{0.8152} & \cellcolor{blue!5} \underline{0.7967} & \cellcolor{blue!5} \underline{0.8113} & \cellcolor{blue!5} \underline{0.7262} & \cellcolor{blue!5} \underline{0.8177} & \cellcolor{blue!5} \underline{0.7758} & \cellcolor{blue!5} \underline{0.8370} \\
		& TSCheater-w & 0.5540 & 0.6234 & 0.6110 & 0.6298 & 0.4679 & 0.4880 & 0.4892 & 0.4792 \\
		& \cellcolor{blue!10} \textbf{\methodname{} (ours)} & \cellcolor{blue!10} \textbf{0.9314} & \cellcolor{blue!10} \textbf{0.9083} & \cellcolor{blue!10} \textbf{0.9219} & \cellcolor{blue!10} \textbf{0.9183} & \cellcolor{blue!10} \textbf{0.9458} & \cellcolor{blue!10} \textbf{0.9153} & \cellcolor{blue!10} \textbf{0.9206} & \cellcolor{blue!10} \textbf{0.9165} \\
		\bottomrule
	\end{tabularx}
\end{table*}

\subsection{Results and Analysis}
\label{sec:results}

\textbf{Attack effectiveness.}
Without changing a single grapheme, \methodname{} lowers accuracy by 0.4045--0.5049 on \textit{TNCC-title} and 0.1580--0.2790 on \textit{TU\_SA} (Table~\ref{tab:results}).
It exceeds \textit{TSAttacker} on all eight victim models by 0.0010--0.1403.
Relative to the strongest baseline on each victim model, it attains 79--89\% of the \textit{ADV} on \textit{TNCC-title} and 51--60\% on \textit{TU\_SA}.
Because all methods share the saliency-weighted ordering, we attribute the gap to the candidate space: the baselines choose among many candidates for each syllable or word, whereas \methodname{} admits exactly one, $\phi_{\cT}(s_i)$, and only for $i\in\cI$.
As for every baseline, \textit{Tibetan-BERT} is the least affected victim on both datasets, and robustness is not monotonic in model size, consistent with evidence that model size alone does not determine adversarial robustness~\cite{asante-etal-2026-decomposed}.

\textbf{Perturbation magnitude and semantic similarity.}
\methodname{} yields relatively large \textit{LD} and relatively low \textit{CS}, yet neither reflects a perceptible change.
Its \textit{LD} equals the number of basic-set code points in the switched clusters: switching $b_k$ to $e_k$ costs $|b_k|-1$ deletions and one substitution, and no alignment is cheaper since $e_k$ does not occur in $x$; re-encoding the word in Fig.~\ref{fig:tibetan}, for instance, costs $4+2=6$ edits.
On orthography, the perturbation vanishes: by Proposition~1(iii), the canonicalized distance $\mathit{LD}(x,\cT^{-1}(x'))$ is exactly 0 for \methodname{}, whereas it equals \textit{LD} for the baselines, whose adversarial texts lie in $\cB^{*}$, where $\cT^{-1}$ is the identity.
Likewise, as $\gamma(x')=\gamma(x)$, any deviation of \textit{CS} from 1 stems solely from how the \textit{Tibetan-BERT} encoder represents extension-set code points: the lower \textit{CS} shows that the encoder underlying the metric is itself sensitive to the switch, which is further evidence of the vulnerability rather than a loss of semantics.

\begin{figure}[t]
	\centering
	\includegraphics[width=\linewidth]{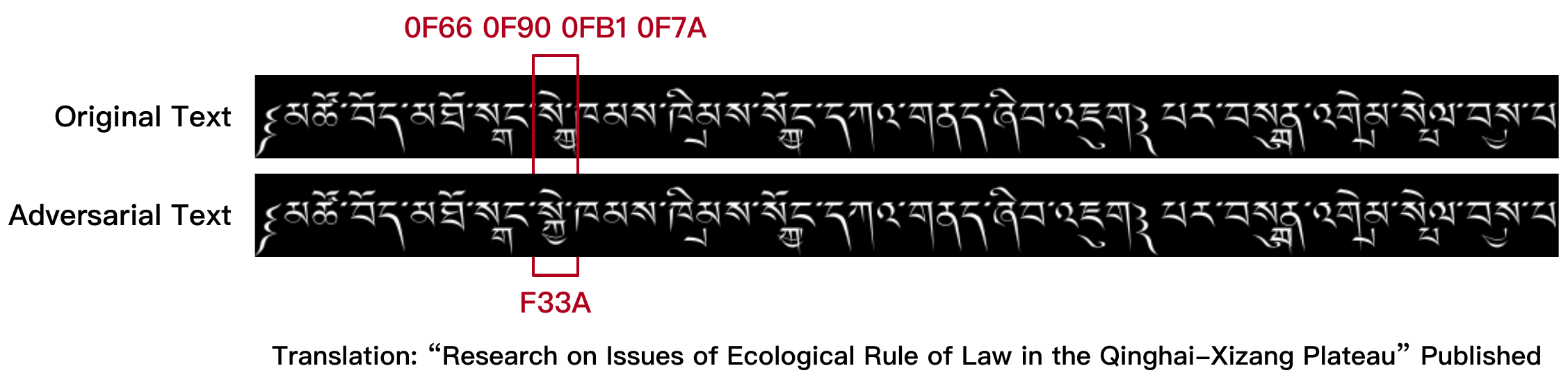}
	\caption{Adversarial example generated by \methodname{} on TNCC-title. Switching the boxed syllable from four basic-set code points to one private-use code point changes the prediction of \textit{CINO-base-v2} from ``Environment'' to ``Education''.}
	\label{fig:example}
\end{figure}

\textbf{Visual similarity.}
\textit{VS}, the only metric computed on rendered text, is the closest proxy for human perception.
\methodname{} attains the highest \textit{VS} on all eight victim models (0.9083--0.9458), exceeding the best baseline, \textit{TSCheater-s} (0.7145--0.8370), by 0.08--0.22.
The residual gap from 1 stems from glyph design rather than orthography: a font may draw a precomposed glyph with slightly different positioning or advance width than the stack it composes at rendering time, and since \textit{VS} correlates whole-text images pixel by pixel, even a small difference in advance width shifts every subsequent glyph.
Fig.~\ref{fig:example} illustrates the former effect: only the subjoined letters of the precomposed glyph are placed differently.
The results thus decouple what a model reads from what a human sees: metrics defined over code points or embeddings register a substantial perturbation where the rendered text barely changes.
\methodname{} removes the visible perturbation almost entirely.

\section{Discussion}
\label{sec:discussion}

\textbf{Defense.}
Rejecting private-use code points also rejects legitimate extension-set text, and stripping them, as Hugging Face's BERT normalizer does for Unicode category C, deletes clusters.
The remedy is to canonicalize, i.e., to apply $\cT^{-1}$ in the tokenizer's normalizer before any such removal.
Since $\cT^{-1}$ is the identity on $\cB^{*}$, the canonicalized classifier $F\circ\cT^{-1}$ coincides with $F$ on basic-set input, and by Proposition~1(iii) it returns $F(x)$ on every adversarial text of \methodname{}, which reduces the \textit{ADV} of the attack to exactly zero.
No retraining is needed: SentencePiece~\cite{kudo-richardson-2018-sentencepiece} compiles custom rewrite rules into the model file, and BERT's normalizer~\cite{devlin-etal-2019-bert} already hard-codes rules for CJK ideographs, so $\cT^{-1}$ can ship with the tokenizer.

\textbf{Broader implications.}
Evasion is not the worst use of such a gap.
An adversary able to contribute training data, which our threat model does not assume, could adopt a switching pattern as a backdoor trigger, for which CCS switching is close to ideal: it is standard-compliant text rather than a rare word, a homograph, or an invisible character, so it neither reads as anomalous to an annotator nor is stripped by the filters that catch those triggers~\cite{10.1145/3460120.3484576}.
The exposure is worst where resources are thinnest, since corpora drawn from few sources are cheap to influence~\cite{10646610} and extension-set text occurs legitimately in the wild.
Canonicalizing corpora before filtering and deduplication, rather than after, closes this door as well.
We urge researchers to bring trustworthy NLP into low-resource and multilingual settings.

\section{Conclusion}
\label{sec:conclusion}

When a script admits more than one CCS, encoding itself becomes an attack surface: re-encoding a text changes what a model reads but not what a reader reads.
Whereas substitution attacks approximate imperceptibility within a semantic or visual neighborhood, CCS switching searches the preimage of the orthography and changes no grapheme by construction; in Tibetan, whose extension sets lie in private-use space, it also provably survives Unicode normalization.
\methodname{} lowers the accuracy of eight victim models by up to 50.49 percentage points while attaining the highest visual similarity of all compared attacks, above even \textit{TSCheater}, which selects its candidates by visual similarity.
Two lessons follow.
First, imperceptibility must be judged on what a reader sees, since code-point and embedding metrics register a substantial perturbation where no grapheme has changed.
Second, Unicode normalization is not enough: tokenizers should map every CCS in which a script circulates onto a canonical one, which for Tibetan nullifies the attack exactly and without retraining.
Future work will extend CCS switching to multilingual large language models.
Robustness to what a text says begins with invariance to how it is encoded.

\section{Acknowledgments}
This work is supported by the Science and Technology Strategic Consulting Project of the Chinese Academy of Engineering (2025-XZ-16-06), the Project of the China Tibetology Literature Resources Data Center (2025SJ003), the Key Project of the Natural Science Foundation of Xizang Autonomous Region (XZ202401ZR0040), and the Major Project of the Science and Technology Program of Xizang Autonomous Region (XZ202601ZD0010).

\bibliographystyle{IEEEbib}
\bibliography{refs}

\end{document}